\documentclass[
 reprint,
 amsmath,amssymb,
 aps,
 prl,
 superscriptaddress,
]{revtex4-2}

\usepackage{graphicx}
\usepackage{bm}
\usepackage[hidelinks]{hyperref}

\newcommand{\We}{\mathit{We}}
\newcommand{\Oh}{\mathit{Oh}}
\newcommand{\dd}{\mathrm{d}}
\newcommand{\slog}{\mathcal{S}}

\begin{document}

\title{Fractal complexity of a fragmenting fluid interface}

\author{Saini Jatin Rao}
\author{Satyaki Chakraborty}
\author{Akhil Aravind}
\author{Akarsh Choudhary}
\author{Saptarshi Basu}
\email{sbasu@iisc.ac.in}
\affiliation{Department of Mechanical Engineering, Indian Institute of Science, Bengaluru 560012, India}

% \date{\today}

\begin{abstract}
A liquid interface subjected to impulsive gas flow undergoes wrinkling, fragmentation, and subsequent smoothing driven by surface tension. Assessing jets fragmented by blast-induced airflow reveals that complexity, quantified by fractal dimension, varies non-monotonically along a common trajectory across flow intensities (Weber number $We \sim 10^{3}-10^{5}$) on the capillary time scale. The forcing sets only how complex the interface becomes; surface tension sets when. The relaxation appears as a smoothing front that climbs the scale space at a capillary-retraction speed, as also described by a scale-entropy framework.
\end{abstract}

\maketitle

When an impulsive airflow interacts with a liquid interface, such as a drop or a jet behind a shock wave, or a wave crest during a storm, the interface undergoes deformation across a wide range of scales. It folds and fragments into sheets and ligaments, ultimately dispersing the liquid into a spray~\cite{villermaux2007,eggers2008,theofanous2011,rao2026annurev}. In between, the disintegrating interface passes through states of extreme geometric complexity, which can naturally be quantified by a fractal dimension $D$~\cite{mandelbrot1967,mandelbrot1982}, as for turbulent interfaces~\cite{sreenivasan1986,sreenivasan1991,catrakis1996} and atomizing sprays~\cite{shavit1995,dumouchel2005,lemoyne2008,dumouchel2009}. If the interface is statistically self-similar, or self-affine, over a range of scales, its geometry within that range is characterized by $D$ and the bounding scales alone. The number of boxes of size $\ell$ needed to cover it then scales as $N\propto\ell^{-D}$, so that the interface length resolved at scale $\ell$ grows as $\ell^{1-D}$~\cite{mandelbrot1982}; this sets the interfacial area, and hence the surface energy, available for fragmentation and for heat and mass transfer. Power laws of the same kind relate the fragment statistics to a fractal dimension~\cite{turcotte1986}, and multiscale descriptions of atomizing liquids use such scale-dependent measures to follow the atomization process~\cite{lemoyne2008,dumouchel2009}. The evolution of $D$ therefore tracks the state of the fragmenting interface and connects it to the spray that follows. Under a transient forcing, this complexity cannot last: it rises from the smooth state ($D=1$) and falls back to it. What sets the extent and pace of this rise and fall?

The intuitive answer is the competing disruptive and restoring forces. At large Weber numbers ($\We=\rho_g u_g^2d/\sigma$), inertia dominates aerobreakup, and the events are characterized by the inertial time scale $t_i=(d/u_g)(\rho_l/\rho_g)^{1/2}$~\cite{ranger1969,theofanous2011,sharma2021,rao2026annurev}, where $\rho$ is density, $d$ is the fluid length scale (e.g., diameter of the jet), $\sigma$ is the surface tension, $u$ is velocity, and subscripts $g$ and $l$ represent gas and liquid properties, respectively. The restoring force, in contrast, acts on the capillary time scale $t_c=(\rho_l d^3/\sigma)^{1/2}$, which depends only on the liquid, or on the capillary time $t_\sigma(\ell)=(\rho_l\ell^3/\sigma)^{1/2}$ of a smaller scale $\ell$. Since $t_i=t_c\We^{-1/2}$, the two differ by two orders of magnitude at $\We\sim10^4$, and one would expect the faster, forcing-based time scale to set the pace of the geometric evolution. In this Letter, we examine which of these time scales governs the rise and fall of the fractal dimension of a turbulent liquid jet fragmented by a blast-driven airflow. Two liquids with different capillary times are subjected to the same range of airflows, so that forcing and restoring time scales can be separated without assuming a breakup mechanism, in the spirit of seeking principles rather than mechanisms in fragmentation~\cite{villermaux2025}. We find that, for a given liquid, the evolution of $D$ is independent of the forcing strength in physical time, and that the two liquids overlap when time is normalized with $t_c$. The forcing decides only how complex the interface becomes, whereas surface tension decides when. Because the argument requires only a forcing metric and a restoring time, it may apply to any interface driven far beyond threshold by a brief forcing.

\textit{Experiments.} A vertical liquid jet of diameter $d=6$~mm issues from a metal tube on the axis of a wire-explosion based shock tube pointing downwards~\cite{rao2025blast} (Fig.~\ref{fig:facility}~\cite{SM}). Exploding a copper wire (charging voltage $6$--$10$~kV) produces a blast wave (Mach number $1.28$--$1.68$) and a starting air jet that leaves the tube and sweeps down along the liquid jet. The post-shock air velocity $u_a$ and density $\rho_a$ follow from the normal-shock relations, and the airflow then decays as $u(t)\simeq\hat u\,(t+T)^{-7/4}$~\cite{rao2025selfsimilar}, with a prefactor $\hat u$ common to all charging voltages~\cite{rao2025blast}. Matching $u(0)=u_a$ gives $T=(\hat u/u_a)^{4/7}\approx0.3$--$0.45$~ms, which measures the duration of the strong forcing (Sec.~\ref{sm:cross}~\cite{SM}). We use water and Jet~A, whose capillary times differ by a factor of $1.55$, while their densities differ by $20\%$ and viscous effects are negligible (Ohnesorge numbers $\Oh=\mu_l/(\rho_l\sigma d)^{1/2}\lesssim4\times10^{-3}$, with $\mu_l$ the liquid viscosity). The Weber number based on the post-shock airflow spans $\sim3\times10^{3}$--$2\times10^{4}$ for water and $\sim9\times10^{3}$--$6\times10^{4}$ for Jet~A (Table~\ref{tab:conditions}~\cite{SM}). Two orthogonal shadowgraph views (front, FV; side, SV) are recorded at $75000$~frames per second and $18.5$~px\,mm$^{-1}$. A larger field of view with lower resolution was also recorded for a global overview (Fig.~\ref{fig:facility}(b,c)~\cite{SM}), and coarsening the present images to their resolution confirmed the methods (Sec.~\ref{sm:interface}~\cite{SM}). Time $t=0$ is the instant at which the interface starts to interact with the airflow.

\begin{figure*}[ht]
\includegraphics[width=\textwidth]{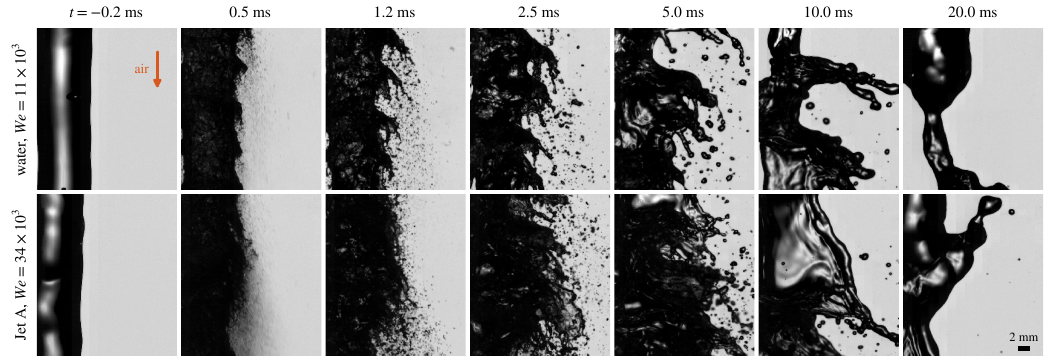}
\caption{\label{fig:images} Front-view shadowgraphs of water (top) and Jet~A (bottom) struck by the same blast ($8$~kV). The air flows down along the jet; the field of view covers one side of the jet. $D$ is measured on the boundary of the liquid still connected to the jet, holes included.}
\end{figure*}

We analyze the parent body, i.e., the liquid still connected to the jet whose boundary is the interface (Fig.~\ref{fig:images}). The detached drops soon leave the field of view; however, when considered for fractal dimension, they yield the same conclusions (Fig.~\ref{fig:variants}~\cite{SM}). The box-counting dimension $D(t)$ of this contour is then the slope of $\ln N$ against $\ln\ell$, where $N$ is the number of boxes of size $\ell$ covering the contour, and is estimated over the scale window $\ell_1$--$\ell_2$ (here $\ell=4$--$32$~px or $0.22$--$1.7$~mm). The local slope $\delta(\ell,t)=-\partial\ln N/\partial\ln\ell$ resolves the complexity scale by scale, representing a local dimensional metric, and $D$ is its average over the window, weighted towards mid-window: $D=\int_0^1 6\eta(1-\eta)\,\delta\,\dd\eta$ with $\eta=\ln(\ell/\ell_1)/\ln(\ell_2/\ell_1)$ (Sec.~\ref{sm:interface}~\cite{SM}). All curves are averaged over the runs of each condition ($4$--$5$ recorded per condition).

\begin{figure}[t]
\includegraphics[width=\columnwidth]{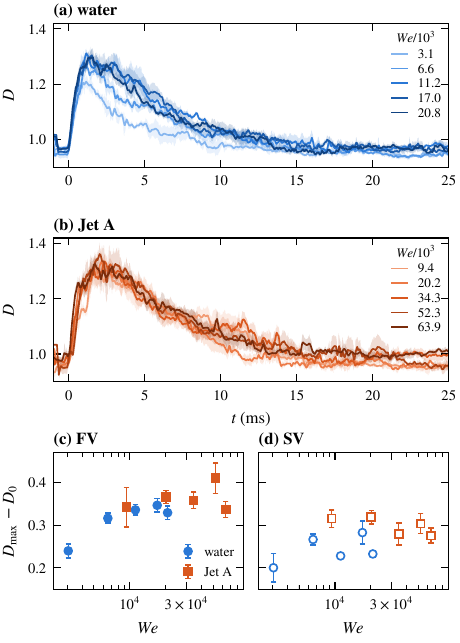}
\caption{\label{fig:D} Fractal dimension of the interface (front view; shading: standard error over runs) for (a) water and (b) Jet~A, $\We$ increasing from light to dark. Peak excess against $\We$ in the (c) front and (d) side views.}
\end{figure}

\textit{Rise and fall.} The smooth jet is stripped within $\sim0.5$--$1$~ms into a frayed interface that is corrugated at every resolved scale by $1$--$2$~ms; it then coarsens into lobes and ligaments and is smooth again after $\sim20$~ms (Fig.~\ref{fig:images}). $D$ follows (Fig.~\ref{fig:D}(a,b)): from its initial value $D_0\approx1$ it rises within $1$--$2.5$~ms to a peak $D_{\max}$ of $1.21$--$1.36$ and returns to $D_0$ within $10$--$15$~ms. The peak $D_{\max}$ grows with $\We$ and saturates at $D_{\max}-D_0\approx0.35$ for $\We\gtrsim6\times10^{3}$, with both liquids close to one curve (Fig.~\ref{fig:D}(c,d)).

What does \emph{not} change is striking. From $6$ to $10$~kV the gas speed doubles and $t_i$ falls by a factor $2.6$, yet the curves of each liquid rise together in plain time (Fig.~\ref{fig:D}(a,b)); for water, the half-rise time, at which $D-D_0$ reaches half of $D_{\max}-D_0$, is $0.37\pm0.04$~ms at every $\We$.

\begin{figure}[t]
\centering
\includegraphics[width=0.91\columnwidth]{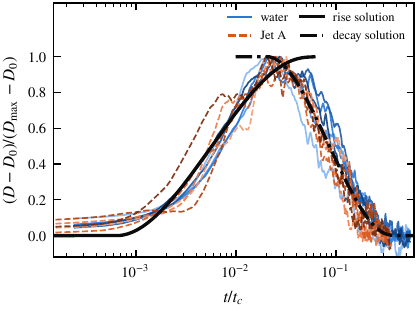}
\caption{\label{fig:collapse} Normalized dimension of all front-view conditions (solid: water; dashed: Jet~A; light to dark: increasing $\We$) against time normalized with the capillary time. Thick lines: solutions of scale-entropy diffusion with rates set by time ($\chi=\hat\chi/t$, $V=\hat V/t$; Sec.~\ref{sm:sed}~\cite{SM}), fitted separately to the rise (solid, $\alpha=0.48$) and to the decay (dash-dotted, $\beta=0.73$) of all curves.}
\end{figure}

\textit{Which time scale?} Two primary classes of time scales are expected to be involved. A forcing time scale that changes with the blast strength: based on inertial dominance $t_i$, or the duration $T$ of the blast-driven airflow. A restoring time scale that depends only on fluid properties: based on capillary effects at the global scale $t_c$ or any fixed smaller scale. For very viscous fluids, dissipation might also play a role. Nonetheless, one may observe that, within a single liquid, the trends overlap even without time normalization. However, Jet~A events are slower. In the FV, its peak, its rise duration, and the end of its relaxation come later than water's at every voltage (by factors $1.68$, $1.70$, and $1.29$ on average). The curves of both liquids and all $\We$ collapse when time is normalized with $t_c$ (Fig.~\ref{fig:collapse}). The overlap across all runs with this normalization is better than when the following abscissas are considered: $t$, $t/T$ or $t/t_i$ (Fig.~\ref{fig:clocks}~\cite{SM}). An inertial time $\propto\rho_l^{1/2}$ makes Jet~A faster by a factor $0.89$, whereas a capillary time $\propto(\rho_l/\sigma)^{1/2}$ makes it slower by $1.55$, which corresponds better with the observations.

This presents a counterintuitive observation of overall slower dynamics of Jet~A cases with higher $\We$. Why should the forcing drop out? It is far beyond the threshold. Even at the smallest resolved scale, the local Weber number exceeds $100$, and the gas can corrugate the interface down to $\sim d/\We\sim10^{-6}$~m. But the forcing is brief, and its duration $\sim T$ is less than $1\%$ of $t_c$ (Table~\ref{tab:conditions}~\cite{SM}). In this limit, $D$ can depend on $\We$ and $T/t_c$ only through how much structure the impulse imprints, and with negligible viscosity, $t_c$ is possibly the only time left~\cite{barenblatt1996}. The forcing survives in the excess $D_{\max}-D_0$ (Fig.~\ref{fig:D}(c,d)). However, the effect of $\We$ can be apparent when the system is resolved over the smaller spatiotemporal scales associated with the impulse. On the same interfaces, for instance, the number of shock-like jumps grows with $\We$~\cite{rao2026spectra}.

\textit{Peak complexity.} The forcing  operates across multiple scales and presents significant challenges in quantification, particularly in the context of aerodynamic forcing. The rise of each scale ends when the gas can no longer act on it. Since the airflow behind the blast decays in the same way for all voltages, the local Weber number $\We_\ell=\rho_{a0} u^2\ell/\sigma$ of a scale $\ell$, with $\rho_{a0}$ the ambient air density, falls to order one at $t_\times(\ell)=(\rho_{a0}\hat u^2\ell/\sigma)^{2/7}-T$. The peak times $t_{\rm pk}(\ell)$ of the individual scales follow $t_{\rm pk}(\ell)\approx t_\times(\ell)$ for $\ell\lesssim0.65$~mm (Fig.~\ref{fig:cross}~\cite{SM}) with no adjustable constant beyond a critical Weber number of one. Larger scales peak later, once the corrugations have reached them.

\begin{figure}[t]
\includegraphics[width=\columnwidth]{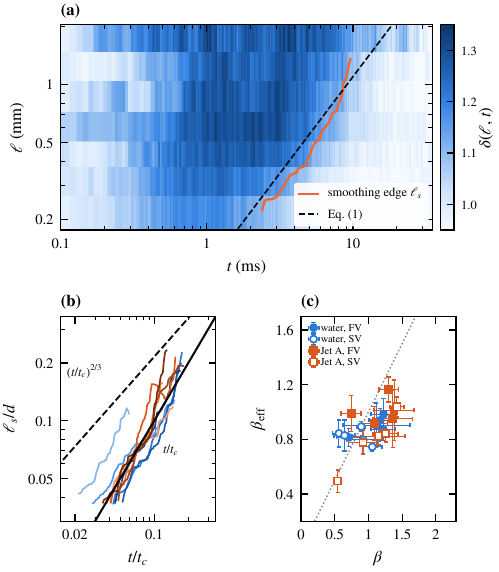}
\caption{\label{fig:scales} (a) Local dimension $\delta(\ell,t)$ of water at $8$~kV (front view) with the smoothing edge $\ell_s$ and Eq.~\eqref{eq:front} (dashed). (b) Smoothing edges of all front-view conditions (blues: water; oranges: Jet~A; light to dark: increasing $\We$) normalized with $d$ and $t_c$, inside the window ($\ell_s/d\leq0.2$), against Eq.~\eqref{eq:front} with $C=1$ (solid) and the local inertio-capillary law (dashed). (c) Exponent $\beta_{\rm eff}$ inferred from the decay of $D(t)$ against the exponent $\beta$ of the edges (filled: front view; open: side view; bars: standard error); dotted: $\beta_{\rm eff}=\beta$.}
\end{figure}

\textit{Relaxation needs effort.} The local dimension shows how the interface relaxes (Fig.~\ref{fig:scales}(a)). The relaxation starts at the smallest scales: below an edge $\ell_s(t)$, the contour is smooth again, and the edge climbs through the window in scale space. We place $\ell_s$ at the smallest scale where $\delta$ still exceeds its value before the interaction, $\delta_0$, by $0.15$. When normalized with $d$ and $t_c$, the observed smoothing edges of all conditions and both liquids collapse onto
\begin{equation}
\ell_s/d\simeq C\,t/t_c
\label{eq:front}
\end{equation}
with $C\approx1$ (Fig.~\ref{fig:scales}(b)), i.e., the edge moves at the constant speed $C(\sigma/\rho_l d)^{1/2}$.

This linear law reveals the effort that relaxation requires. To erase a corrugation, surface tension must displace liquid. If a corrugation of size $\ell$ had to move only its own mass, the balance $\sigma/\ell\sim\rho_l(\ell/t)^2$ would give the inertio-capillary law $\ell\sim(\sigma t^2/\rho_l)^{1/3}=d\,(t/t_c)^{2/3}$~\cite{rayleigh1878,furukawa1985}, whose slope does not match observations (dashed line in Fig.~\ref{fig:scales}(b)). But the corrugations belong to the parent body undergoing asymmetric breakup, and the liquid they push is drawn from it over a depth of order $d$ (as seen in the SV; Fig.~\ref{fig:facility}(c)~\cite{SM}). The momentum balance of such a retracting edge, $\rho_l \,\dot\ell_s^{\,2}\sim\sigma/d $, is that of Taylor and Culick~\cite{taylor1959,culick1960} and it gives Eq.~\eqref{eq:front}. Smoothing is probably thus limited by the slowest capillary speed in the system defined by the body, and not by the fast local one (Sec.~\ref{sm:effort}~\cite{SM}).

The decay of $D$ is due to this smoothing edge sweeping the window. For a smooth range below $\ell_s\propto t^\beta$, the kernel average decays with a mean slope $-\overline{\dd D/\dd\ln t}=\beta(D_{\max}-D_0)/\Lambda$, where $\Lambda=\ln(\ell_2/\ell_1)$ is the log-width of the window (Sec.~\ref{sm:sed}~\cite{SM}). The exponent inferred in this way from $D(t)$, $\beta_{\rm eff}=-\Lambda\,\overline{\dd D/\dd\ln t}/(D_{\max}-D_0)$, therefore has to agree with the exponent $\beta$ measured directly on the edges (Fig.~\ref{fig:scales}(b)). This is realized in Fig.~\ref{fig:scales}(c): in the front view, $\beta_{\rm eff}=0.90\pm0.06$ and $\beta=1.09\pm0.22$ for water, and $\beta_{\rm eff}=1.01\pm0.10$ and $\beta=1.18\pm0.27$ for Jet~A. The decay of the global dimension thus directly measures the smoothing edge.

\textit{Dynamics in scale space.} Scale-entropy diffusion~\cite{queirosconde2003,lemoyne2008,dumouchel2009} offers a mechanism-free description: $\delta$ is a field in log-scale $\slog=\ln\ell$ that spreads across scales with a diffusivity $\chi$ and drift towards larger scales at a speed $V$, $\partial_t\delta+V\partial_\slog\delta=\chi\,\partial_\slog^2\delta$. With constant coefficients, it predicts an exponential approach to a plateau, on a time set by $\chi$. But constant coefficients are fixed rates, and our tests suggest none since the forcing has dropped out, the capillary time of a scale varies by a factor $23$ across the window, and $t_c$ is two orders of magnitude longer than the events themselves. For closure, assuming time sets the rates, $\chi=\hat\chi/t$ and $V=\hat V/t$, with $\hat\chi$ and $\hat V$ constants. In logarithmic time $\theta=\ln t$, the equation then has constant coefficients, $\partial_\theta\delta+\hat V\partial_\slog\delta=\hat\chi\,\partial_\slog^2\delta$, and its window average changes at a constant rate in $\ln t$, independent of $\hat\chi$ (Sec.~\ref{sm:sed}~\cite{SM}). The smoothing edge $\ell_s\propto t^{\beta}$ found above is such a drift, with $\hat V=\beta$. By analogy, the rise can be described by the upper end $\ell_+$ of the corrugated range, which climbs from below the window as $\ell_+\propto t^{\alpha}$, i.e., at a constant rate $\hat V=\alpha$. Fitted separately to the rise and to the decay of all FV curves in $t/t_c$, the two solutions reproduce both stages and cross near the peak (Fig.~\ref{fig:collapse}), with $\alpha=0.48$, $\beta=0.73$, and negligible diffusion. Scale-entropy diffusion thus presents a suitable description of the problem, provided its rates are set by time itself.

\textit{The rise.} The rise to $D_{\max}$ is not driven by the gas either. Unlike $\ell_s$, the upper end $\ell_+$ cannot be followed reliably in the $\delta$ maps, since the corrugation starts below the smallest resolved scale and all resolved scales gain complexity nearly together (Fig.~\ref{fig:scales}(a)). Its rate $\alpha=0.48$ is therefore deduced from the fit of the rise solution to the window-averaged dimension (Fig.~\ref{fig:collapse}), and represents a mean rate of growth. Gas-driven growth would extend the corrugated range at least linearly in time, $\ell\propto t$ ($\alpha=1$) for folds driven by local stress~\cite{ranger1969,theofanous2011} and $\ell\propto t^2$ ($\alpha=2$) for bulk acceleration~\cite{joseph1999,marmottant2004}, or on the time scale $t_i$ (Sec.~\ref{sm:sed}~\cite{SM}). The measured rate is lower, and the rise collapses when time is normalized with $t_c$. The fine structure imprinted by the impulse is carried up through the scales by capillary processes, such as perforation of stripped sheets, retraction of rims, and formation of ligaments~\cite{taylor1959,villermaux2004,villermaux2007}, with surface tension acting as a scale-transfer agent rather than merely a restoring force~\cite{thiesset2025}.

The fall of $D$ associated with upward climb of the smoothing edge recalls an inverse cascade, but three-wave capillary wave turbulence carries energy towards small scales and has no inverse cascade~\cite{nazarenko2011}, and it decays freely by dissipation, not by transfer to large scales~\cite{deike2012}. A closer analogy is decaying Burgers turbulence, where small-scale structure is removed by the merging of jumps rather than by a flux through the scales~\cite{bec2007}.

In the saturated regime $D_{\max}\approx1.31$ (FV), comparable to planar sections of turbulent interfaces~\cite{sreenivasan1986,sreenivasan1989}. A self-affine contour whose elevation spectrum decays with wavenumber $k$ as $k^{-\beta_k}$ has $D=(5-\beta_k)/2$ if its elevation is a Gaussian signal~\cite{mandelbrot1982}; the $k^{-2}$ spectra measured on these interfaces~\cite{rao2026spectra} would then give $D=1.5$, whereas a few sparse jumps produce the same spectrum with $D$ close to $1$. The measured $D\approx1.3$ lies in between, consistent with capillary wave turbulence hidden beneath Burgers-like jumps~\cite{rao2026spectra}.

Nothing above used a breakup mechanism. The argument needs a forcing metric $\Pi_F$ (here $\We$), a restoring time $t_R$ (here $t_c$), and a forcing that is far beyond threshold and brief compared with $t_R$. It then predicts that (i) the amplitude of complexity depends on $\Pi_F$ alone and saturates, (ii) all timings scale with $t_R$, so that different materials overlap when time is normalized with $t_R$, (iii) relaxation is an edge moving at the slowest restoring speed, and (iv) complexity changes at constant rates in logarithmic time. Premixed flames wrinkled by a turbulent puff, or corrugated by shock waves~\cite{aravind2026proci}, provide an analog in which the forcing metric is $u'/S_L$, with $u'$ the turbulent velocity fluctuation and $S_L$ the laminar flame speed. Wrinkles of every size are erased by propagation at $S_L$, i.e., by a linear smoothing front, producing a saturated dimension~\cite{gouldin1987,kerstein1988,peters2000}. 

\textit{Conclusion.} The geometric complexity of a fragmenting interface at impulsive, large Weber numbers rises and falls on common path when normalized with capillary time scale. The forcing decides how complex the interface becomes, up to a saturated $D\approx1.3$. Capillarity determines the pace through a rise that carries an imprinted structure across scales, a peak where the decaying airflow falls below the capillary threshold of each scale, and a smoothing edge that advances at the capillary speed of the parent body. The inertial time scale $t_i$ remains the time scale of deformation and stripping, but not of the multiscale geometry that follows.

\begin{acknowledgments}
S. J. R. and A. A. acknowledge the Prime Minister's Research Fellowship (PMRF). S. B. acknowledges support from the J.C. Bose Grant by Anusandhan National Research Foundation (ANRF) and Indian National Academy of Engineering (INAE) Chair professorship.

\end{acknowledgments}

\bibliography{references}

\clearpage
\onecolumngrid
\begin{center}
{\large\bfseries Supplemental Material for ``Fractal complexity of a fragmenting fluid interface''}\\[6pt]
Saini Jatin Rao, Satyaki Chakraborty, Akhil Aravind, Akarsh Choudhary and Saptarshi Basu\\[2pt]
{\itshape Department of Mechanical Engineering, Indian Institute of Science, Bengaluru 560012, India}
\end{center}
\vspace{6pt}

\setcounter{secnumdepth}{2}
\setcounter{section}{0}
\setcounter{figure}{0}
\setcounter{table}{0}
\setcounter{equation}{0}
\renewcommand{\thesection}{S\arabic{section}}
\renewcommand{\thesubsection}{\thesection.\arabic{subsection}}
\renewcommand{\thefigure}{S\arabic{figure}}
\renewcommand{\thetable}{S\arabic{table}}
\renewcommand{\theequation}{S\arabic{equation}}

\noindent This Supplemental Material follows the Letter: the experiments (Sec.~\ref{sm:exp}); the estimator of the dimension, its averaging and its robustness (Sec.~\ref{sm:interface}); the tests of the candidate time scales (Sec.~\ref{sm:clock}); the local-dimension maps and the smoothing edge (Sec.~\ref{sm:maps}); the capillary relaxation that sets the speed of the edge (Sec.~\ref{sm:effort}); the end of the rise (Sec.~\ref{sm:cross}); and the scale-entropy description and the solutions fitted in Fig.~\ref{fig:collapse} (Sec.~\ref{sm:sed}). Unless stated otherwise, values are given for the front view, and a value for a liquid is the mean over the five Weber numbers, with their standard deviation.

\section{Experiments}\label{sm:exp}

\begin{figure}[!htb]
\centering
\includegraphics[width=\linewidth,height=0.85\textheight,keepaspectratio]{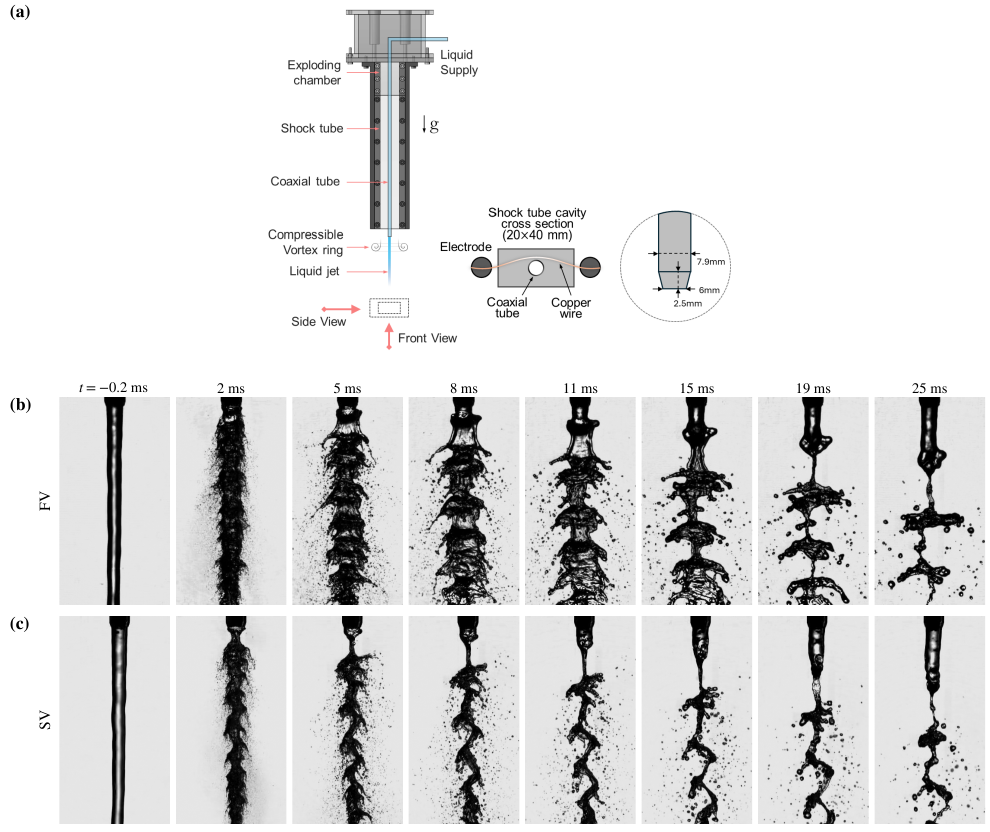}
\caption{\label{fig:facility}(a) Set-up: shock tube with the exploding wire (cross section in the middle) and the coaxial liquid supply; the inset shows the nozzle. The rectangles below the tube mark the imaged region, viewed from the front and the side. (b,c) Wide-field images of the turbulent water jet at $\We=1.7\times10^{4}$ in front view (b) and side view (c), from before the interaction ($t=-0.2$~ms) to $t=25$~ms; the airflow is directed downward along the jet.}
\end{figure}

\textbf{Facility.} A thin copper wire ($35$~SWG) at the closed end of a shock tube of rectangular cross section ($20\times40$~mm$^2$, length $325$~mm) is exploded by a pulsed power supply ($2$~kJ capacitor bank) charged to $6$--$10$~kV (Fig.~\ref{fig:facility}(a)). The resulting blast wave leaves the open end with a Mach number $M_s=1.28$--$1.68$, measured from the shock trajectories, and is followed by an airflow that decays within $\approx0.3$--$0.45$~ms~\cite{rao2025blast}. The liquid is supplied through a tube mounted coaxially inside the shock tube and issues downward as a jet of diameter $d=6$~mm (inset of Fig.~\ref{fig:facility}(a)), so that the blast and the airflow behind it travel down along the jet. The velocity $u_a$ and density $\rho_a$ of the air behind the shock follow from the normal-shock relations for air, and define the Weber number $\We=\rho_au_a^2d/\sigma$ and the inertial time scale $t_i=(d/u_a)(\rho_l/\rho_a)^{1/2}$~\cite{ranger1969,theofanous2011}. The capillary time of the jet is $t_c=(\rho_ld^3/\sigma)^{1/2}$. The airflow then decays as $u(t)\simeq\hat u\,(t+T)^{-7/4}$, where $T$ measures the duration of the strong forcing (Sec.~\ref{sm:cross}). All conditions are listed in Table~\ref{tab:conditions}.

\textbf{Liquids and jets.} Water and Jet~A issue at $1.70$ and $1.77$~L\,min$^{-1}$, with similar velocities $U_j\approx1.0$~m\,s$^{-1}$; at these flow rates the jet surface is wrinkled before the interaction (turbulent jets). Viscous effects are negligible, $\Oh\lesssim4\times10^{-3}$ (Table~\ref{tab:conditions}).

\textbf{Imaging.} The jet is imaged by back-lit shadowgraphy simultaneously in front view (FV) and side view (SV), with two high-speed cameras (Photron SA5) fitted with macro lenses (Tokina AT-X PRO M100 F2.8 D), each facing a white light source with diffuser plates. The analysis uses a field of view of $256\times312$~px ($13.8\times16.8$~mm$^2$, $54~\mu$m per pixel, i.e., $18.5$~px\,mm$^{-1}$) on one side of the jet, recorded at $75$~kfps. Four to five runs are recorded for each condition.

\textbf{Wide field of view.} Figure~\ref{fig:facility}(b,c) shows the whole jet in a wider field of view ($160~\mu$m per pixel, $50$~kfps) for the water jet at $\We=1.7\times10^{4}$. Within $2$~ms, the jet is stripped along its entire length. In the FV, the corrugations coarsen and then spread laterally over several jet diameters, eventually forming a fishbone-like pattern, and the jet undergoes pinching-like dynamics along its length. In the SV, the same structures appear flatter, with a lower transverse spread, and the apparent width of the body stays of the order of the jet diameter $d$. This asymmetry is attributed to the airflow emanating from the rectangular opening of the shock tube. The liquid that a retracting corrugation can draw from the body is therefore limited to a depth of order $d$, which supports $H\sim d$ for the retraction speed in Sec.~\ref{sm:effort}. The wide-field images were recorded in separate runs; here they serve only to test the effect of resolution (Sec.~\ref{sm:interface}).

\begin{table}[!htb]
\caption{\label{tab:conditions}Experimental conditions. Top: Mach number of the blast wave, air velocity and density behind it, the resulting Weber number and inertial time scale for each liquid, and the duration of the strong forcing $T=(\hat u/u_a)^{4/7}$ (Sec.~\ref{sm:cross}). Bottom: liquids and jets ($Re=\rho_lU_jd/\mu_l$, $\Oh=\mu_l/(\rho_l\sigma d)^{1/2}$).}
\begin{ruledtabular}
\begin{tabular}{ccccccccc}
Charging voltage (kV) & $M_s$ & $u_a$ (m\,s$^{-1}$) & $\rho_a$ (kg\,m$^{-3}$) & $\We$, water & $\We$, Jet~A & $t_i$, water (ms) & $t_i$, Jet~A (ms) & $T$ (ms) \\
\hline
6 & 1.28 & 144 & 1.76 & $3.1\times10^{3}$ & $9.4\times10^{3}$ & 0.99 & 0.88 & 0.45 \\
7 & 1.40 & 198 & 2.00 & $6.6\times10^{3}$ & $2.0\times10^{4}$ & 0.68 & 0.60 & 0.37 \\
8 & 1.51 & 245 & 2.23 & $1.1\times10^{4}$ & $3.4\times10^{4}$ & 0.52 & 0.46 & 0.33 \\
9 & 1.62 & 289 & 2.44 & $1.7\times10^{4}$ & $5.2\times10^{4}$ & 0.42 & 0.37 & 0.30 \\
10 & 1.68 & 312 & 2.56 & $2.1\times10^{4}$ & $6.4\times10^{4}$ & 0.38 & 0.34 & 0.29 \\
\end{tabular}
\vspace{6pt}
\begin{tabular}{lcc}
 & water & Jet~A \\
\hline
$\rho_l$ (kg\,m$^{-3}$), $\sigma$ (mN\,m$^{-1}$), $\mu_l$ (mPa\,s) & 998, 72, 1.0 & 782, 23.4, 1.22 \\
$\Oh$, $t_c$ (ms) & $1.5\times10^{-3}$, 55 & $3.7\times10^{-3}$, 85 \\
flow rate (L\,min$^{-1}$) & 1.70 & 1.77 \\
$U_j$ (m\,s$^{-1}$) & 1.00 & 1.04 \\
$Re$ & $6.0\times10^{3}$ & $4.0\times10^{3}$ \\
\end{tabular}
\end{ruledtabular}
\end{table}

\section{Estimators and averaging}\label{sm:interface}

\textbf{Box counting.} The window is covered by grids of boxes of side $\ell=1$--$128$~px (four grid offsets) and $N(\ell)$ boxes contain the interface. $D$ is the least-squares slope of $-\ln N$ against $\ln\ell$ over $\ell_1=4$ to $\ell_2=32$~px ($0.22$--$1.73$~mm, $\Lambda=\ln(\ell_2/\ell_1)=\ln8$), the range over which the estimator was validated: it returns $0.97$--$0.99$ for a straight edge and $1.20$ for a Koch island of dimension $1.262$. The local dimension is $\delta(\ell,t)=-\dd\ln N/\dd\ln\ell$.

\textbf{The slope as a weighted average.} With $\slog=\ln\ell$ (the log-scale coordinate used throughout), the scale entropy $\Sigma=\ln N$ (Sec.~\ref{sm:sed}) and uniform sampling in $\slog$ between $\slog_1=\ln\ell_1$ and $\slog_2=\ln\ell_2$, the local dimension is $\delta=-\dd\Sigma/\dd\slog$ and the least-squares slope is $D=-\int(\slog-\bar\slog)\,\Sigma\,\dd\slog\big/\int(\slog-\bar\slog)^2\dd\slog$, with $\bar\slog=(\slog_1+\slog_2)/2$ and $\int_{\slog_1}^{\slog_2}(\slog-\bar\slog)^2\dd\slog=\Lambda^3/12$. Integrating by parts gives $-\int(\slog-\bar\slog)\,\Sigma\,\dd\slog=\tfrac12\int(\slog-\slog_1)(\slog_2-\slog)\,\delta\,\dd\slog$, hence
\begin{equation}
D=\int_0^1w(\eta)\,\delta\,\dd\eta,\qquad w=6\eta(1-\eta),\qquad \eta=\frac{\slog-\slog_1}{\Lambda}=\frac{\ln(\ell/\ell_1)}{\Lambda},
\label{eq:kernel}
\end{equation}
with $\int_0^1w\,\dd\eta=1$ and cumulative weight $\mathcal W(\eta)=\int_0^\eta w(\eta')\,\dd\eta'=3\eta^2-2\eta^3$. A feature at mid-window weighs $3/2$, one near either end almost nothing. Before the interaction the local dimension $\delta_0(\ell)$ is nearly uniform, and its kernel average is $D_0$.

\begin{figure}[!htb]
\centering
\includegraphics[width=0.85\textwidth]{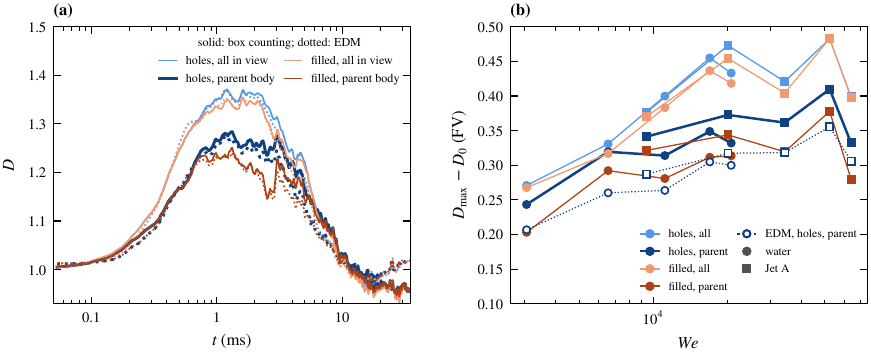}
\caption{\label{fig:variants} (a) $D(t)$ of water at $8$~kV (front view) for four definitions of the interface (blues: holes kept; oranges: holes filled; light: all liquid in view; dark: parent body) and two estimators (solid: box counting; dotted: EDM). Thick line: the definition used in the Letter. (b) Peak excess against $\We$ for each variant (same colours as in (a); circles: water; squares: Jet~A; open symbols, dotted: EDM).}
\end{figure}

\textbf{Variants and resolution.} Fig.~\ref{fig:variants} compares the parent body with all the liquid in view (i.e. parent body + fragments), genuine holes kept or filled, and box counting with a Euclidean Distance Map (EDM, or Minkowski) estimator~\cite{dubuc1989,berube1999}. The variants differ slightly in amplitude because the detached drops add contour, but they share the timing of rise, peak, and decay, and their peak excess grows and saturates with $\We$ in the same way. The wide-field images (Sec.~\ref{sm:exp}) were analyzed in the same way, and the images of the analysis field of view were coarsened to their resolution ($160~\mu$m per pixel). The timing is unchanged; the excess at a given physical scale depends weakly on pixel size (the coarsened parent body retains $\sim 90\%$ of it).

\textbf{Averaging.} Curves are ensemble means (standard error over runs) smoothed over $0.2$~ms; $D_0$ is the mean over $-1<t<0$~ms. The local-dimension maps and smoothing edges (Sec.~\ref{sm:maps}) were computed and averaged again for all runs.

\section{Which time scale? The tests in detail}\label{sm:clock}

\textbf{Candidates and predictions.} Forcing time scales: the inertial time scale $t_i=(d/u_a)(\rho_l/\rho_a)^{1/2}$ and the duration of the strong forcing $T$. Both shrink as the blast strengthens (by $2.6$ and $1.6$ from $6$ to $10$~kV), and at equal voltage $t_i$ is shorter in Jet~A by $(\rho_{\rm J}/\rho_{\rm W})^{1/2}=0.885$, while $T$, a property of the gas flow, is the same. Restoring time scales: the capillary time of the jet $t_c$ and the capillary time $t_\sigma(\ell)=(\rho_l\ell^3/\sigma)^{1/2}$ of any fixed scale. Neither depends on the blast, and both are longer in Jet~A by $[(\rho_l/\sigma)_{\rm J}/(\rho_l/\sigma)_{\rm W}]^{1/2}=1.552$. A time set by the crossover of a decaying forcing with capillarity (Sec.~\ref{sm:cross}) scales as $\sigma^{-2/7}$.

\begin{figure}[!htb]
\centering
\includegraphics[width=0.85\textwidth]{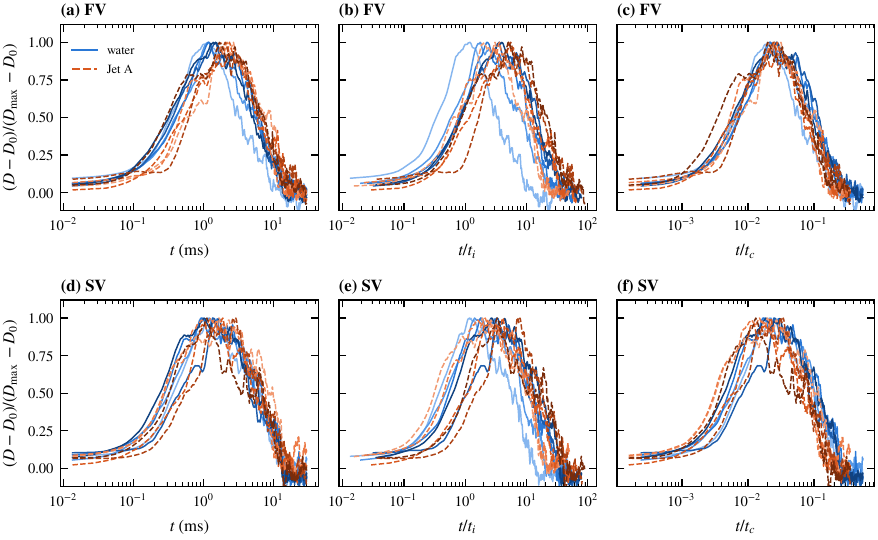}
\caption{\label{fig:clocks} Normalized dimension of all conditions (solid: water; dashed: Jet~A; light to dark: increasing $\We$) in the front (a--c) and side (d--f) views, against $t$, $t/t_i$ and $t/t_c$.}
\end{figure}

\textbf{Collapse across liquids.} Fig.~\ref{fig:clocks} shows the curves in $t$, $t/t_i$ and $t/t_c$ for both views: $t_i$ separates the conditions of each liquid in the order of $\We$ and pulls the liquids apart, $t_c$ brings them together.

\begin{figure}[!htb]
\centering
\includegraphics[width=0.45\textwidth]{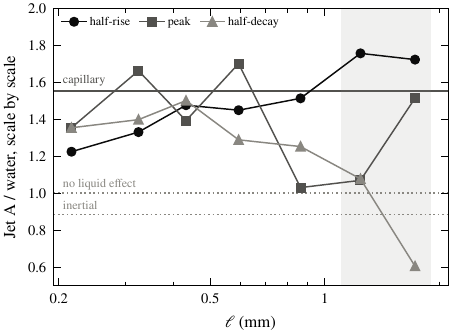}
\caption{\label{fig:ratios} Jet~A/water ratio of the half-rise, peak and half-decay times of the local dimension at equal voltage, scale by scale (front view; median over voltages). Horizontal lines: predictions of an inertial time scale, of no liquid dependence and of a capillary time scale. The shaded scales are near the top of the window, where the edge arrives late and the ratios are noisy.}
\end{figure}

\textbf{Scale by scale.} The same events read from the local dimension $\delta(\ell,t)$ of each scale (Fig.~\ref{fig:ratios}) show that Jet~A is slower at every scale of the window.
Within the window, the half-rise time grows only weakly with $\ell$, i.e.\ all scales gain complexity nearly together; the half-decay grows faster, as the smoothing edge sweeps upward.

\section{Local dimension and smoothing edge}\label{sm:maps}

\begin{figure}[!htb]
\centering
\includegraphics[width=0.85\textwidth]{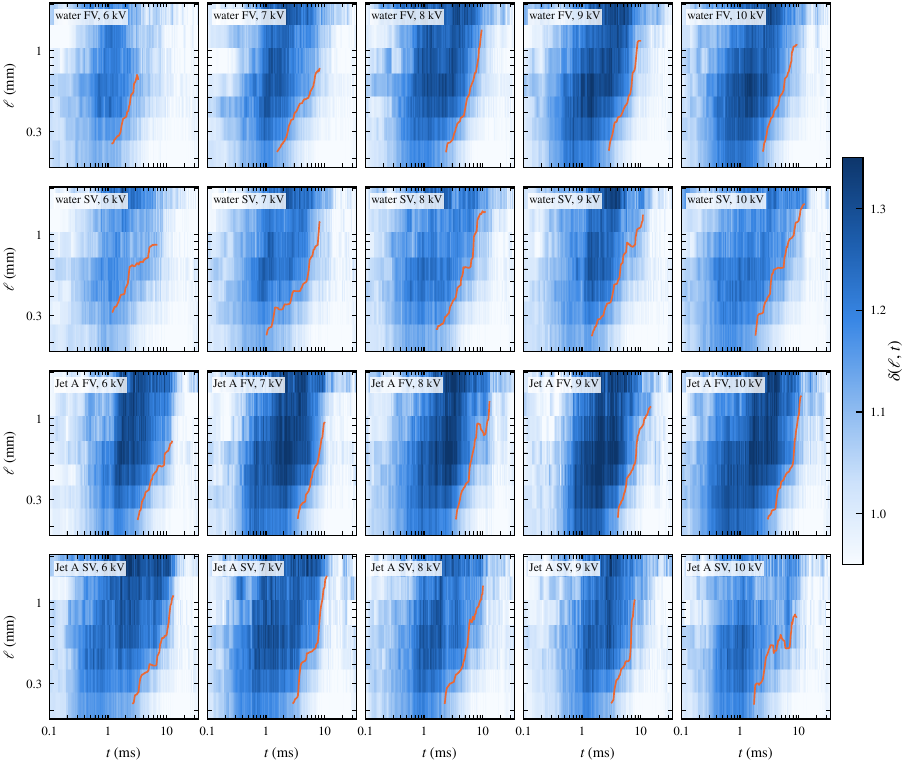}
\caption{\label{fig:maps} Run-mean local dimension $\delta(\ell,t)$ (box counting) for all conditions: rows, water FV, water SV, Jet~A FV, Jet~A SV; columns, $6$--$10$~kV. Orange: smoothing edge, smoothed after tracking and shown while it climbs through the window. The Jet~A $7$~kV front-view map contains a patch with $\delta<1$ at $12$--$17$~ms that is an imaging artefact.}
\end{figure}

\textbf{Maps.} Fig.~\ref{fig:maps} shows the run-mean $\delta(\ell,t)$ of all conditions. During the rise, the excess ($\delta>1$) appears at all scales of the window, and after the peak (at around a millisecond) it disappears from smaller scales.

\textbf{Edge.} At each scale the excess $\delta(\ell,t)-\delta_0(\ell)$ is measured from the pre-interaction value $\delta_0(\ell)$ (maps smoothed over $0.2$~ms in time, and, for tracking the edge only, over one scale step). After the peak, the edge $\ell_s(t)$ is the smallest scale whose excess is still at least $\Delta\delta=0.15$; scales whose excess never exceeds $0.02$ are ignored, and the edge is tracked only while it lies inside the window. The tracked edge is then smoothed by a running median of $\ln\ell_s$ over $\pm0.05$ decade in $t$. Over its sweep of the window, its exponent $\beta$ is the slope of $\ln\ell_s$ against $\ln t$, and $C$ the geometric mean of $(\ell_s/d)/(t/t_c)$.

\textbf{The decay of $D$ as an edge sweep.} Let the contour be smooth ($\delta=\delta_0\approx D_0$) below $\ell_s$ and corrugated ($\delta=\delta_f$) above, with $\ell_s\propto t^\beta$, i.e.\ $\eta_s=\beta\ln(t/t_s)/\Lambda$, where $t_s$ is the time at which the edge enters the window. Equation~\eqref{eq:kernel} gives $D-D_0=(\delta_f-D_0)[1-\mathcal W(\eta_s)]$. The mean slope (averaged over the sweep of the edge across the window) is therefore
\begin{equation}
-\overline{\frac{\dd D}{\dd\ln t}}=\frac{\beta\,(\delta_f-D_0)}{\Lambda}
\label{eq:betaeff}
\end{equation}
since $\delta_f-D_0 \equiv D_{\max}-D_0$ when the corrugated range spans the window at the peak. The result does not depend on the width of the edge (Sec.~\ref{sm:sed}). So $\beta_{\rm eff}\equiv-\Lambda\,\overline{\dd D/\dd\ln t}/(D_{\max}-D_0)$ can be calculated based on the mean decay slope of $D(t)$ after the peak $D_{\max}$ (the least-squares slope of $D$ against $\ln t$ from the peak until the excess has fallen to $10\%$). As measured $\beta_{\rm eff}=0.90\pm0.06$ (water) and $1.01\pm0.10$ (Jet~A), against smoothing edge exponents $\beta=1.09\pm0.22$ and $1.18\pm0.27$ (FV). The SV gives similar values (Fig.~\ref{fig:scales}(c)). 

\section{Capillary relaxation}\label{sm:effort}

Consider an edge of the corrugated interface retracting under surface tension. Per unit length of edge, the capillary force is of order $\sigma$, and it accelerates the liquid that the edge sets in motion, of thickness $H$. If the retracting edge collects this liquid as it advances, as for a free sheet, its momentum per unit length is $m\dot x_e$, with $x_e$ the distance retracted and $m=\rho_lHx_e$ the mass collected, and $\dd(m\dot x_e)/\dd t \sim \sigma$ has the constant-speed solution
\begin{equation}
\dot x_e \sim \left(\frac{\sigma}{\rho_lH}\right)^{1/2},
\label{eq:tc}
\end{equation}
the Taylor--Culick law~\cite{taylor1959,culick1960}. The relaxation law depends on what $H$ is.

\textit{(i) The corrugation moves only its own mass}, $H\sim\ell$. A corrugation of size $\ell$ is then erased in $t \sim \ell/\dot x_e\sim(\rho_l\ell^3/\sigma)^{1/2}$ (same as $t_\sigma(\ell)$), and the smallest surviving corrugation grows as $\ell_s\sim(\sigma t^2/\rho_l)^{1/3}=d\,(t/t_c)^{2/3}$ which gives $\beta=2/3$.

\textit{(ii) The corrugations are attached to the parent body}, and their retraction drags liquid of the body, $H\sim d$ (the depth of the body seen in the SV, Fig.~\ref{fig:facility}(c)). The speed is then the same at every scale, $\dot\ell_s=C(\sigma/\rho_ld)^{1/2}$, which gives Eq.~\eqref{eq:front} with $\beta=1$, $\ell_s/d=C\,t/t_c$.

The data select (ii). The edges have $\beta\approx1$; those of both liquids collapse on $\ell_s/d=C\,t/t_c$ with $C=0.92\pm0.09$ (water, $7$--$10$~kV) and $1.06\pm0.10$ (Jet~A); their geometric mean is $0.99$, hence $C\approx1$ in Eq.~\eqref{eq:front} (the water $6$~kV edge, whose decay starts early, is left out of this mean).
Relaxation appears to be limited not by the fast capillary speed of the small corrugation but by the slow capillary speed of the body that has to move: this is the effort that smoothing requires. The same structure appears in premixed flames, whose wrinkles of every size are erased by propagation at the laminar flame speed. However, further investigation is necessary to prove this hypothesis.

\section{End of the rise: forcing--restoring crossover}\label{sm:cross}

\textbf{The decaying forcing.} Behind the blast, the air velocity at the tube exit decays as $u(t)\simeq\hat u\,(t+T)^{-7/4}$, with $\hat u=2\times10^{-4}$~m\,s$^{3/4}$~\cite{rao2025selfsimilar}, the same for all charging voltages~\cite{rao2025blast}. Requiring $u(0)=u_a$ gives $T=(\hat u/u_a)^{4/7}$ (Table~\ref{tab:conditions}). $T$ is the duration of the strong forcing: the initial decay time is $|u/\dot u|_{t=0}=(4/7)T$, $u$ halves at $t\approx0.49\,T$. Its small magnitude relative to $t_c$ can be expressed as $T/t_c=(3.4$--$8.2)\times10^{-3}$, which makes the forcing impulsive.

\begin{figure}[!htb]
\centering
\includegraphics[width=0.42\textwidth]{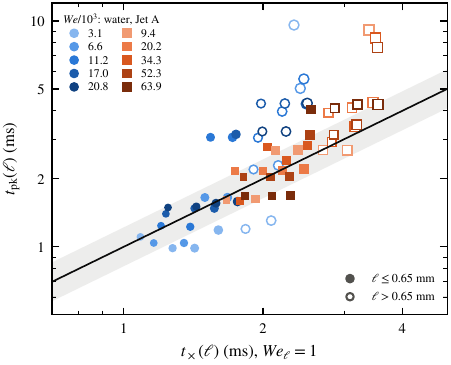}
\caption{\label{fig:cross} Peak time $t_{\rm pk}(\ell)$ of each scale of the $\delta$ maps against the forcing--restoring crossover time, Eq.~\eqref{eq:cross} with $\We_c=1$, for all front-view conditions: water (circles, blues) and Jet~A (squares, oranges), $\We$ increasing from light to dark as listed. Filled: $\ell\leq0.65$~mm; open: larger scales; symbol size grows with $\ell$. Line: equality; band: $\We_c=0.5$--$2$.}
\end{figure}

\textbf{Crossover.} A scale $\ell$ can be corrugated by the gas while its local Weber number $\We_\ell=\rho_{a0} u^2\ell/\sigma$ hypothetically exceeds a critical value $\We_c$, the scale-by-scale analogue of the critical Weber number of drop breakup~\cite{hinze1955,pilch1987}, which we take to be of order one. On the decaying tail, this ends at
\begin{equation}
t_\times(\ell)+T=\left(\frac{\rho_{a0}\hat u^{2}\ell}{\We_c\,\sigma}\right)^{2/7}.
\label{eq:cross}
\end{equation}
Fig.~\ref{fig:cross} plots the peak time of each scale $t_{\rm pk}(\ell)$ of the $\delta$ maps against crossover time $t_\times(\ell)$ for $\We_c=1$, for all FV conditions with both liquids ($\We=3.1\times10^{3}$--$2.1\times10^{4}$ for water and $9.4\times10^{3}$--$6.4\times10^{4}$ for Jet~A). For $\ell=0.2$--$0.65$~mm the ratio $t_{\rm pk}/t_\times$ has median $1.00$ (interquartile range $0.90$--$1.13$), in both liquids and with no systematic trend with $\We$. A factor of two in $\We_c$ changes $t_\times+T$ by only $2^{2/7}=1.22$ (shaded band in Fig.~\ref{fig:cross}). Larger scales peak later than $t_\times$ since at the crossover they are not yet fully corrugated, and their peak is set by the arrival of the corrugations rather than by the end of the forcing.

\section{Scale-entropy diffusion without an intrinsic rate}\label{sm:sed}

This section derives the description used in the Letter and the solutions of Fig.~\ref{fig:collapse}. The notation follows Sec.~\ref{sm:interface}: $\slog=\ln\ell$ is the log-scale coordinate, $\eta=(\slog-\slog_1)/\Lambda$ its position within the window, $w(\eta)=6\eta(1-\eta)$ the kernel of Eq.~\eqref{eq:kernel}, $\delta_0$ the local dimension of the smooth interface (taken uniform, so that its kernel average is $D_0$) and $\delta_f$ that of the fully corrugated interface.

\textbf{The transport equation.} The scale entropy~\cite{queirosconde2003} is $\Sigma(\slog,t)=\ln N(\ell,t)$, so that the local dimension is $\delta=-\partial\Sigma/\partial\slog$. Scale-entropy diffusion (SED)~\cite{queirosconde2003,lemoyne2008,dumouchel2009} postulates that $\Sigma$ is transported across scales, without reference to a mechanism, by diffusion with a scale diffusivity $\chi$, together with a source (or sink) term~\cite{queirosconde2003}. In place of that term, we allow for a drift of scale entropy towards larger scales at a speed $V$, which a moving edge requires,
\begin{equation}
\frac{\partial\Sigma}{\partial t}+V\frac{\partial\Sigma}{\partial\slog}=\chi\frac{\partial^2\Sigma}{\partial\slog^2}.
\end{equation}
If $\chi$ and $V$ do not depend on $\slog$, differentiating with respect to $\slog$ and changing sign shows that $\delta$ obeys the same equation,
\begin{equation}
\frac{\partial\delta}{\partial t}+V\frac{\partial\delta}{\partial\slog}=\chi\frac{\partial^2\delta}{\partial\slog^2}.
\label{eq:sed}
\end{equation}
Since $\slog$ is dimensionless, $\chi$ and $V$ have the dimension of a rate (s$^{-1}$): the equation contains a time scale through its coefficients and nowhere else.

\textbf{No intrinsic rate is available.} A constant rate $\chi$ (or $V$) must be built from a time scale of the problem. The forcing time scales $t_i$ and $T$ are excluded by the tests of Sec.~\ref{sm:clock}: $D(t)$ does not change with them. The capillary time of a scale, $t_\sigma(\ell)$, depends on $\slog$; it varies by $8^{3/2}\approx23$ across the window, so it cannot provide a single rate for the whole window, whereas all scales rise nearly together (Fig.~\ref{fig:ratios}). The capillary time of the jet, $t_c$, is a single time, but the events occur at $t/t_c\approx10^{-3}$--$10^{-1}$, i.e., long before the body responds as a whole. In such an intermediate range, a time-invariant description cannot contain any fixed time scale~\cite{barenblatt1996}. Assuming coefficients representing rates are proportional to $1/t$, we get
\begin{equation}
\chi=\frac{\hat\chi}{t},\qquad V=\frac{\hat V}{t},
\label{eq:closure}
\end{equation}
with dimensionless constants $\hat\chi$ and $\hat V$. The time scale $t_c$ (with $d$) still appears, but only as the unit in which the onset times of the fronts, and hence their positions, are measured (see the solutions below).

\textbf{Constant coefficients in logarithmic time.} Let $\theta=\ln t$. By the chain rule, $\partial/\partial t=(\dd\theta/\dd t)\,\partial/\partial\theta=t^{-1}\partial/\partial\theta$. Substituting Eq.~\eqref{eq:closure} in Eq.~\eqref{eq:sed} gives
\begin{equation}
\frac{\partial\delta}{\partial\theta}+\hat V\frac{\partial\delta}{\partial\slog}=\hat\chi\frac{\partial^2\delta}{\partial\slog^2}.
\label{eq:sedlog}
\end{equation}
In the variables $(\slog,\theta)=(\ln\ell,\ln t)$, the transport has constant coefficients: a drift at speed $\hat V$ and a diffusion with diffusivity $\hat\chi$. In the frame moving with the drift, it reduces to the heat equation. Consider a front that enters at log-scale $\slog_0$ at time $t_0$ as a step between the corrugated value $\delta_f$ on one side and $\delta_0$ on the other. The solution of the heat equation for a step initial condition is an error function~\cite{carslaw1959,crank1975}, so
\begin{equation}
\delta(\slog,t)=\delta_0+(\delta_f-\delta_0)\,\tfrac12\operatorname{erfc}\!\left[\pm\frac{\slog-\slog_0-\hat V\ln(t/t_0)}{\sqrt{4\hat\chi\ln(t/t_0)}}\right],
\label{eq:erfc}
\end{equation}
with the upper sign for a corrugated range below the front and the lower sign for a smooth range below it. Its consequences are:
(i) the front centre is at $\slog=\slog_0+\hat V\ln(t/t_0)$, i.e., $\ell=\ell_0(t/t_0)^{\hat V}$ with $\ell_0=e^{\slog_0}$: a constant drift in logarithmic variables is a power law in physical variables, which is why the smoothing edge of Eq.~\eqref{eq:front} corresponds to $\hat V=\beta\approx1$;
(ii) its width in $\slog$ is $[4\hat\chi\ln(t/t_0)]^{1/2}$, which grows only as the square root of $\ln(t/t_0)$;
(iii) for $\hat\chi\to0$ the front is a sharp step moving at $\hat V$.
With a constant diffusivity instead, the classical SED solution for a corrugated band of log-width $L$ held at $\delta_f$ at one end approaches the plateau exponentially, as $e^{-t/\tau^*}$ with $\tau^*=4L^2/(\pi^2\chi)$, which is the law usually fitted to the rise~\cite{lemoyne2008,dumouchel2009}.

\textbf{The window average.} With $D=\int_0^1w\,\delta\,\dd\eta$ (Eq.~\eqref{eq:kernel}) and $\partial_\slog=\Lambda^{-1}\partial_\eta$, Eq.~\eqref{eq:sedlog} gives, after one integration by parts of the drift term (first term) and two of the diffusive term (second term), with $w(0)=w(1)=0$, $w'=6-12\eta$ and $w''=-12$,
\begin{equation}
\frac{\dd D}{\dd\theta}=\frac{\hat V}{\Lambda}\int_0^1w'\delta\,\dd\eta+\frac{\hat\chi}{\Lambda^2}\left[6\,\delta(1)+6\,\delta(0)-12\int_0^1\delta\,\dd\eta\right].
\label{eq:dDdtheta}
\end{equation}
For a sharp smoothing edge at $\eta_s(\theta)$, with $\delta=\delta_0$ below and $\delta_f$ above, the two terms on the right-hand side of Eq.~\eqref{eq:dDdtheta}, the drift term (first term) and the diffusive term (second term), are $-(\hat V/\Lambda)(\delta_f-\delta_0)\,w(\eta_s)$ and $(6\hat\chi/\Lambda^2)(\delta_f-\delta_0)(2\eta_s-1)$, respectively. The edge crosses the window in an interval $\Lambda/\hat V$ of $\ln t$, since $\dd\eta_s/\dd\theta=\hat V/\Lambda$. Over this sweep, the drift term (first term) integrates to the full drop, $-(\delta_f-\delta_0)\int_0^1w\,\dd\eta_s=-(\delta_f-\delta_0)$, while the diffusive term (second term), antisymmetric about mid-window, integrates to zero. The mean rate over the sweep is therefore
\begin{equation}
\overline{\frac{\dd D}{\dd\theta}}=-\frac{\hat V\,(\delta_f-\delta_0)}{\Lambda},
\label{eq:meanrate}
\end{equation}
which does not depend on $\hat\chi$. For a front of finite width, Eq.~\eqref{eq:erfc}, the same holds to leading order: the total drop is $\delta_f-\delta_0$ and the transit time of the front centre is $\Lambda/\hat V$ in $\ln t$; diffusion only rounds $D(t)$ at the beginning and end of the sweep. Equation~\eqref{eq:meanrate} with $\hat V=\beta$ is Eq.~\eqref{eq:betaeff}; with $\hat V=\alpha$, for a corrugated range opening from below, it gives the mean rate of the rise, $+\alpha(\delta_f-\delta_0)/\Lambda$. Both laws are logarithmic in time on average, $D\simeq D_0\pm(\text{const.})\ln t$.

\textbf{The solutions of Fig.~\ref{fig:collapse}.} The rise and the decay are each described by a single front of the form of Eq.~\eqref{eq:erfc}, written in window coordinates. With $\slog=\slog_1+\Lambda\eta$, a front that enters the window at its bottom ($\slog_0=\slog_1$) at time $t_0$ has its centre at $\eta_f(t)=\hat V\ln(t/t_0)/\Lambda$, so that Eq.~\eqref{eq:erfc} becomes
\begin{equation*}
\delta(\eta,t)=\delta_0+(\delta_f-\delta_0)\,\tfrac12\operatorname{erfc}\!\left[\pm\frac{\Lambda\,(\eta-\eta_f)}{\sqrt{4\hat\chi\ln(t/t_0)}}\right].
\end{equation*}
Inserting this profile in the kernel average, Eq.~\eqref{eq:kernel}, and dividing by $\delta_f-\delta_0=D_{\max}-D_0$ (which assumes that the corrugated range spans the window at the peak) gives the normalized dimension $y=(D-D_0)/(D_{\max}-D_0)=\int_0^1w\,\tfrac12\operatorname{erfc}[\pm\Lambda(\eta-\eta_f)/(4\hat\chi\ln(t/t_0))^{1/2}]\,\dd\eta$. The two stages differ only in the sign, i.e., in which side of the front is corrugated.

\textit{Rise.} The corrugated range lies below the front (upper sign). Its centre, $\eta_+(t)=\alpha\ln(t/t_1)/\Lambda$, is the upper end $\ell_+$ of the corrugated range, which reaches the bottom of the window at $t_1$; its diffusivity is $\hat\chi_r$, and the rise solution is $y_r(t)=\int_0^1w\,\tfrac12\operatorname{erfc}[\Lambda(\eta-\eta_+)/(4\hat\chi_r\ln(t/t_1))^{1/2}]\,\dd\eta$. For a sharp front ($\hat\chi_r\to0$), $\tfrac12\operatorname{erfc}$ becomes a step equal to one below $\eta_+$ and zero above it, and $y_r=\int_0^{\eta_+}w\,\dd\eta=\mathcal W(\eta_+)$: $y_r$ grows from $0$ to $1$ as $\ell_+$ climbs from $\ell_1$ to $\ell_2$.

\textit{Decay.} The smooth range lies below the smoothing edge (lower sign). Its centre, $\eta_s(t)=\beta\ln(t/t_2)/\Lambda$, enters the window at $t_2$, with diffusivity $\hat\chi_d$. Using $\tfrac12\operatorname{erfc}(-z)=1-\tfrac12\operatorname{erfc}(z)$ and $\int_0^1w\,\dd\eta=1$, the decay solution is $y_d(t)=1-\int_0^1w\,\tfrac12\operatorname{erfc}[\Lambda(\eta-\eta_s)/(4\hat\chi_d\ln(t/t_2))^{1/2}]\,\dd\eta$, which reduces to $1-\mathcal W(\eta_s)$ for a sharp edge: $y_d$ falls from $1$ to $0$ as $\ell_s$ climbs from $\ell_1$ to $\ell_2$.

\textit{Fits.} Each solution is fitted by least squares to the ten FV curves on a common grid of $t/t_c$: the rise solution to the data before the peak of each curve (parameters $t_1/t_c$, $\alpha$, $\hat\chi_r$), and the decay solution to the data after it ($t_2/t_c$, $\beta$, $\hat\chi_d$). The fits give $\alpha=0.48$ with $t_1=0.65\times10^{-3}\,t_c$, and $\beta=0.73$ with $t_2=0.020\,t_c$; both diffusivities reach the lower bound ($\hat\chi_r,\hat\chi_d\leq10^{-3}$), i.e., the fronts are sharp. The rms residuals are $0.076$ (rise) and $0.080$ (decay), and the two solutions cross near the peak (Fig.~\ref{fig:collapse}).

\textbf{What the fit does and does not say.} The window average fixes the mean rates $\alpha$ and $\beta$, Eq.~\eqref{eq:meanrate}, but cannot distinguish a sharp front from a broad one. The maps show that the rise is broad, since all scales rise nearly together (Fig.~\ref{fig:ratios}), so $\alpha$ is a mean rate of growth rather than the speed of a sharp front, while the relaxation is a sharp edge. Either way, a rise driven by the gas would have $\alpha\geq1$. Folds driven by the local stress balance $\rho_l\ell/t^2\sim\rho_gu_g^2/\ell$~\cite{ranger1969,theofanous2011}, so that a fold of size $\ell$ forms in $t\sim(\ell/u_g)(\rho_l/\rho_g)^{1/2}=t_i\ell/d$ and the corrugated range grows as $\ell\sim d\,t/t_i$ ($\alpha=1$); displacements driven by the bulk acceleration $a\sim\rho_gu_g^2/(\rho_ld)$~\cite{joseph1999,marmottant2004} grow as $\ell\sim at^2=d\,(t/t_i)^2$ ($\alpha=2$). Both scale with $t_i$ and would therefore depend on $\We$, unlike the data.

\end{document}